\documentclass[9pt, conference]{IEEEtran}
\IEEEoverridecommandlockouts
\usepackage{amsmath,amssymb,amsfonts}
\usepackage{algorithmic}
\usepackage{graphicx}
\usepackage{textcomp}
\usepackage{xcolor}
\usepackage[backend=biber, style=numeric]{biblatex}
\usepackage{multirow}
\usepackage{booktabs}   % \toprule, \midrule, \bottomrule in Table 1
\usepackage{xurl} 
\usepackage{comment}
\makeatletter
\def\tablename{Table}
\def\thetable{\arabic{table}}
\let\@IEEEorigmakecaption\@makecaption
\long\def\@makecaption#1#2{%
\ifx\@captype\@IEEEtablestring
\@IEEEfigurecaptionsepspace
\setbox\@tempboxa\hbox{\normalfont\footnotesize {#1.}\nobreakspace\nobreakspace #2}%
\ifdim\wd\@tempboxa>\hsize
\setbox\@tempboxa\hbox{\normalfont\footnotesize {#1.}\nobreakspace\nobreakspace}%
\parbox[t]{\hsize}{\normalfont\footnotesize\noindent\unhbox\@tempboxa#2}%
\else\hbox to\hsize{\normalfont\footnotesize\hfil\box\@tempboxa\hfil}\fi
\else\@IEEEorigmakecaption{#1}{#2}\fi}
\makeatother
\def\BibTeX{{\rm B\kern-.05em{\sc i\kern-.025em b}\kern-.08em
    T\kern-.1667em\lower.7ex\hbox{E}\kern-.125emX}}
\begin{document}

\title{A Runtime Multiprogramming Approach for Neutral Atom Quantum Computers
}
\author{\IEEEauthorblockN{Hongzheng Zhu\textsuperscript{*}, Mihir Mahesh\textsuperscript{*}, Runzhou Tao}
\IEEEauthorblockA{\textit{Department of Computer Science, University of Maryland}, College Park, MD, USA \\
hzhu1238@umd.edu, mmahesh@terpmail.umd.edu, rztao@umd.edu \\
\textsuperscript{*}Equal Contribution}
}

\maketitle

%We need to rerun these numbers fairly on an actual workstation rather than on my laptop
%Add a few sentences from figure 1
\begin{abstract}
 Neutral Atom Quantum Processing Units (QPUs) offer a promising path to reliable quantum advantage by dynamically transporting qubits to share information. Because computation relies on this physical movement, qubit placement and routing schedules heavily dictate a program's latency. Existing offline toolchains attempt to optimize these configurations at compile time. However, these static approaches require incoming cloud programs to wait until the current batch finishes and force programs to be static. To bridge this gap, we introduce an operating system that performs placement and routing at run time. As programs arrive, it dynamically parallelizes their computations and optimizes placement with a fast dynamic programming powered heuristic. When measurement results become available, it resolves conditional branches to execute the correct logic. On a continuous stream of workloads, our system reduces makespan by 1.5–2.1$\times$, and turnaround by 1.6-1.9 times relative to previous work. It also reduces total classical processing time by 3.6–9.2$\times$ compared to existing offline compilation frameworks.

\end{abstract}


% Introduction. Included from conference_101719.tex via \input{intro}.
% Citation keys match refs.bib.
\section{Introduction}
\label{sec:intro}
% Rewritten in the style of the QVM/HyperQ introduction. Previous version: intro_old_backup.tex.
Neutral atom quantum processing units (QPUs) offer high-fidelity operations and highly scalable qubit counts, making them one of the most promising paths to practical quantum advantage. They are now offered as cloud services~\cite{braketaquila,wurtz2023aquila}, can run continuously for hours~\cite{chiu2025}, and are projected to exceed 20,000 physical qubits by 2030~\cite{queraroadmap}. A neutral atom QPU holds its qubits as atoms in a grid of optical traps and physically moves them with steerable tweezers, so any two qubits can be brought together to interact. This movement is not free: a move is orders of magnitude longer than a gate~\cite{bluvstein2024}, so where qubits are placed and how they are routed largely determine how long a program runs. Its programs are also increasingly \emph{dynamic}, measuring qubits mid-computation and using the outcomes to decide what to do next~\cite{muniz2025,bluvstein2025}.

While classical computers rely on an operating system to share the hardware among programs and respond to events, the software infrastructure for neutral atom QPUs is primitive at best. Each program is compiled offline into a complete schedule of atom moves and gates, which the QPU executes by itself until it completes. This model falls short in two ways. First, it cannot share the machine: most programs use only a fraction of a large array, leaving much of the machine, including the tweezers that move its atoms, idle. Second, it cannot respond to events: in a dynamic circuit, which atoms must move next is not known until a measurement completes, so an offline compiler must either schedule movement for every branch~\cite{quantinuumh2} or give up on the circuit, as existing zoned compilers do.

While extensive research has optimized atom movement~\cite{zac,zap,powermove} and some efforts run multiple programs together~\cite{multiq,dynamo}, all of them decide statically at compile time. Multiprogramming compilers fix a batch in advance, so a late program waits for the whole batch even when there is room, and none of them runs dynamic circuits. Addressing both shortcomings requires placing and routing atoms at run time, with knowledge of which programs are running and which measurement outcomes have arrived. %Systems for superconducting QPUs such as HyperQ~\cite{hyperq} share the machine by giving programs disjoint regions of fixed qubits, which is insufficient when co-running programs also contend for the tweezers and must be coordinated in time as well as space.

%Inspired by the success of operating systems in sharing classical computers, we present an operating system for neutral atom QPUs that places and routes atoms at run time. As in the classical stack, the compiler produces the program and the OS decides at run time how resources are allocated, how the hardware is shared, and how to respond to events. Our compiler turns each program, independently of other programs and of the QPU's geometry, into a \emph{layered circuit} of parallel two-qubit gates whose measurement-dependent branches are resolved at run time. The OS admits a program when the machine has room for it, then composes the next layers of all executing programs into a single stage, so new programs join mid-execution and finished programs release their resources immediately.

Inspired by the success of operating systems in classical computers, we present an operating system for neutral-atom QPUs that places and routes atoms at \emph{run time}. As in the classical software systems, where there is an explicit division between the compiler and OS, our system's compiler produces the program, and its OS decides at run time how to allocate resources, share the hardware, and respond to events. Our system compiles each program into a \emph{layered circuit}, a sequence of layers that each hold gates that can execute in parallel. The OS then admits a program when the machine has room for it and composes the next layers of all executing programs into a single \emph{stage} that the machine executes together. Once the stage has been composed, the OS places and routes the atoms to execute the operations. Finally, it sends these instructions to the hardware for it to execute on the QPU.

%Deciding placement at run time leaves far less time than a compiler has, since each stage must be ready before the hardware finishes the previous one. Our insight is that the physics that makes placement important also makes it tractable: the tweezers' rows and columns cannot cross, so atoms moved together keep their relative order. We leverage this insight to design a dynamic programming based placer over gates ordered by position, which minimizes the number of movements and the longest move, in time linear in the number of gates. The OS thus stays ahead of the hardware. For dynamic circuits, the OS generates a layer with a conditional two-qubit gate only after its measurements complete, so atoms move only for the branch taken, and lets the other programs proceed in the meantime to hide feedforward latency.

Placing atoms at run time leaves far less time than a compiler has, because the OS must have each stage ready before the hardware finishes the previous one. Our insight is that the rule that restricts atom movement also makes placement simple. Atoms that move together cannot cross one another, so they keep their relative order. The OS uses this order to place gates with dynamic programming, which keeps the number of moves small and the longest move short. The dynamic program runs in time linear in the number of gates, so the OS stays ahead of the hardware. For dynamic circuits, the OS plans the moves for a conditional gate only after its measurement outcome arrives, so atoms move only for the branch that the program takes. The other programs keep running in the meantime, which hides the wait.

We have implemented our system and evaluated it in simulation against the single-program compiler ZAC~\cite{zac} and the multiprogramming compiler MultiQ~\cite{multiq}, charging its run-time placement to execution time. On a 23-circuit workload with online arrivals, our system reduces makespan by 1.5--2.1$\times$ and mean turnaround by 1.6--1.9$\times$, with fidelity within 8\% of previous works. Its total classical processing time is 3.6--9.2$\times$ less than existing tools spend compiling the same workload. It also correctly executes 79 jobs from 13 dynamic-circuit families that neither baseline runs, finishing 1.5$\times$ sooner than running them one at a time.

\section{Background and Related Works}
\label{sec:background}

\subsection{Zoned Neutral-Atom Processors}
\label{sec:bg-hw}
\begin{figure}[t]
\centering
\includegraphics[width=\columnwidth]{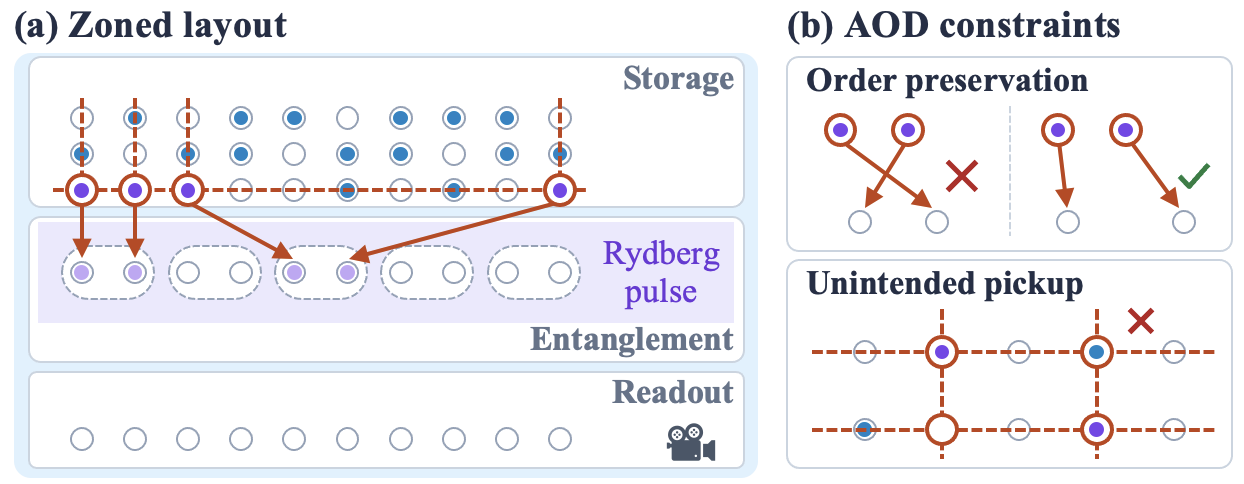}
\caption{A zoned neutral-atom processor. Dashed lines are active AOD rows and columns; ringed atoms are picked up. (a) One rearrangement job moves two gates' atoms from storage into entanglement \emph{cells} (dashed pairs), a short move for the left pair and a long one for the right. (b) A job may not cross rows or columns, nor form an intersection over an atom meant to stay (blue).}
\label{fig:qpu}
\end{figure}

Neutral-atom processors hold each atom in an optical \emph{trap}, a tightly focused laser spot that keeps a single atom in place. Atoms are moved by an acousto-optic deflector (AOD), which forms a movable trap wherever an active row and an active column intersect. In one \emph{rearrangement job}, the AOD activates a set of rows and columns, picks up the atoms at their intersections, moves them together, and drops them off (Figure~\ref{fig:qpu}(a))~\cite{olsqdpqa}. Two properties constrain every job (Figure~\ref{fig:qpu}(b)). First, two rows cannot pass each other, and neither can two columns, so the atoms in a job keep their relative order and atoms picked up by the same row stay in the same row. Second, every intersection picks up whatever atom sits there, so a job must not form an intersection over an atom that is meant to stay in place.
 
Under these movement rules, several architectures have been proposed~\cite{olsqdpqa,enola,atomique,baker2021,losscorrecting,piqasso}. Most neutral-atom processors today use a \emph{zoned} architecture~\cite{bluvstein2024,bluvstein2025,muniz2025}, shown in Figure~\ref{fig:qpu}(a). Atoms idle in a grid of traps called the \emph{storage zone}. When two atoms need to interact, they are moved to the \emph{entanglement zone}, which is made of \emph{cells}, pairs of traps close enough together for two atoms to interact. A single laser pulse, the \emph{Rydberg pulse}, then applies a two-qubit gate to the pair in every occupied cell at once. To be measured, an atom is moved to the \emph{readout zone}, where a camera collects the light it emits to determine whether it is 0 or 1 without disturbing the other atoms.

\subsection{Compiling for Neutral Atom QPUs}
\label{sec:bg-compile}

A compiler for a zoned architecture turns a circuit into \emph{stages}: each stage is the set of two-qubit gates executed by one Rydberg pulse, together with the moves that bring their atoms into place. For each stage the compiler chooses cells for the gates, plans rearrangement jobs that bring the operands there, and decides where atoms go afterward. Extensive research has been done trying to optimize the compilers to reduce program execution time~\cite{powermove, nalac, mqtrouting, ids, mantra}. ZAC~\cite{zac}, for instance, introduced reuse-aware placement for this problem, and ZAIR, an intermediate representation for recording every move in device coordinates. All of them compile each circuit offline into a complete schedule in device coordinates, which the processor executes as given.

\subsection{Sharing the Machine}
\label{sec:bg-multi}

Most programs need a fraction of a large array, so running one circuit at a time leaves much of the array, and the AOD, idle. Existing multiprogramming systems plan ahead. MultiQ~\cite{multiq} compiles each circuit into a rectangular tile with ZAC as its backend and packs tiles into bundles that run together. A bundle is fixed before it starts: a program that arrives later waits for the whole bundle to finish, a tile whose circuit ends early stays idle until then, and the machine waits while the next bundle is planned. DYNAMO~\cite{dynamo} schedules a set of circuits jointly with an SMT solver; the set must be known in advance, solving takes seconds to over an hour, and it targets non-zoned arrays. Neither runs dynamic circuits.
 
On superconducting hardware, HyperQ~\cite{hyperq} and QOS~\cite{qos} also run several programs on one chip, but their qubits are fixed, so sharing reduces to giving programs disjoint regions. These are not applicable to neutral atom because co-running programs also contend for the AOD and the entanglement zone, so their moves must be coordinated in time as well as space.

\subsection{Dynamic Circuits}
\label{sec:bg-dynamic}
\begin{table}[t]
\centering
\footnotesize
\setlength{\tabcolsep}{2.5pt}
\caption{Execution models for neutral-atom processors.}
\label{tab:bg}
\begin{tabular}{@{}lcccc@{}}
\toprule
 & ZAC et al. & MultiQ & FT-Weave & Ours \\
\midrule
Place \& route & offline & offline & partial & online \\
Multi-program  & no      & batched & no      & online \\
Feedforward    & no      & no      & partial & yes \\
\bottomrule
\end{tabular}
\end{table}

Dynamic circuits measure qubits mid-circuit and use the outcomes to choose later operations, such as conditional gates, resets, or loops that repeat until a measurement succeeds. They underlie qubit reuse~\cite{caqr,qubitreuse} and error correction~\cite{aft}. Neutral-atom hardware already supports mid-circuit readout with feedforward~\cite{bluvstein2024,muniz2025,cavitymcm,zeng2026}, but each demonstration uses a control sequence written by hand for one protocol. Such programs also run long and unpredictably, since error-correction experiments repeat dozens of rounds~\cite{muniz2025} and a repeat-until-success loop has no fixed length.
 
Atom movement complicates conditional operations. A conditional two-qubit gate needs its operands moved into the entanglement zone only if its condition holds, which an offline compiler cannot know; it must either schedule transport for every branch, as Quantinuum's trapped-ion compiler does~\cite{quantinuumh2}, or reject the circuit, as zoned compilers currently do.
%(ZAC lists mid-circuit measurement as future work~\cite{zac}).
 
FT-Weave~\cite{ftweave} moves part of this decision into the runtime for early fault-tolerant programs and works at the level of logical qubits. Our system works one level lower, deciding the placement and movement of individual atoms for arbitrary circuits and for many programs at once. Table~\ref{tab:bg} summarizes how these systems differ.

% Design section. Needs \usepackage{amsmath} (equation environment).
% Figure files are placeholders: drop your PDFs/PNGs in and adjust widths.
% Fig.~\ref{fig:overview} is the system diagram you already have.
% Cross-references: \ref{sec:eval} must point at the evaluation section.
\section{System Design}
\label{sec:design}
%Add a fidelity branch
\begin{figure*}[t]
\centering
\includegraphics[width=1\textwidth]{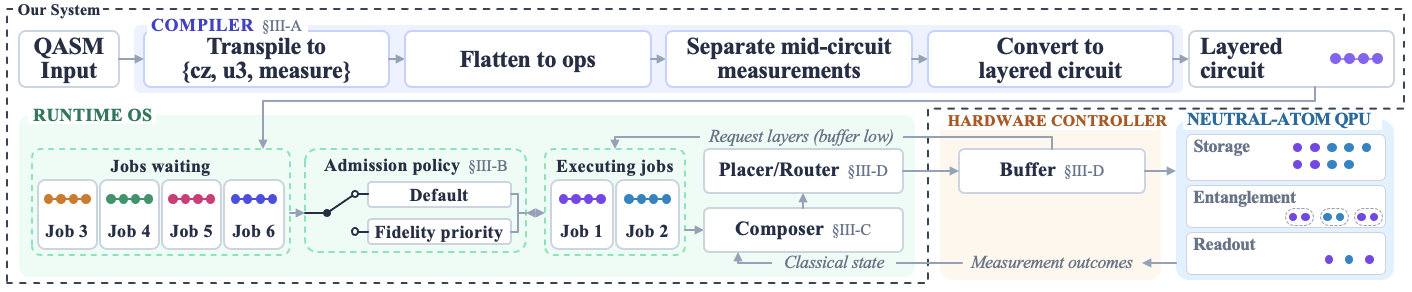}
\caption{Overview of the system: the compiler, the runtime OS, the hardware controller, and the QPU.}
\label{fig:overview}
\end{figure*}

%Mention fidelity here (users can choose)
Figure~\ref{fig:overview} shows how our system runs a program. It first compiles each QASM program once into a \emph{layered circuit} (\S\ref{sec:design-compiler}). At run time, it queues each compiled program as a waiting \emph{job} and admits it when the machine has room, under a policy that favors throughput or fidelity (\S\ref{sec:design-admission}). It then composes the next layers of the executing jobs into a \emph{stage}, reading the classical state to resolve control flow (\S\ref{sec:design-composer}), and it uses dynamic programming to turn the stage into movement and gate instructions (\S\ref{sec:design-placer}). A hardware controller buffers and executes the instructions and requests more stages when its buffer runs low. For dynamic circuits, the hardware returns each mid-circuit measurement outcome, and the OS holds back a job's next stage until the outcomes that the stage depends on arrive (\S\ref{sec:design-dynamic}).
% what happened if you have dynamic circuits.

%Describe using verbs (Name every block from the figure)

%Use active voice instead of passive voice
\subsection{Compiler}
\label{sec:design-compiler}

The compiler accepts an OpenQASM or Qiskit circuit, which may be dynamic, and produces a \emph{layered circuit} that the OS can run one layer at a time. Each layer is a set of two-qubit gates that may execute in parallel, with single-qubit operations between consecutive layers. The compiler proceeds in four steps.

\subsubsection{Transpile}
The compiler uses Qiskit's transpiler to rewrite the circuit into the processor's basis gates, which are a two-qubit gate (CZ), a general single-qubit gate ($U_3$), and measurement. Control flow and classical conditions stay intact.

\subsubsection{Flatten to operations}
The compiler removes the control flow that it can resolve at compile time, which leaves a straight list of operations. It unrolls loops with static bounds. It also removes each \texttt{if} and \texttt{switch} statement, moves the operations of its body into the list, and attaches the statement's condition to each one, so the operation runs only if the condition holds at run time. We call such an operation \emph{conditioned}. For example, \texttt{if (c==1) \char`\{u3 q0; cz q1,q2;\char`\}} becomes two independent operations, \texttt{u3 q0 if c==1} and \texttt{cz q1,q2 if c==1}. The compiler cannot remove control flow that depends on outcomes, namely loops whose exit reads a measurement, branches that enclose such loops, and classical variables. Such control flow divides the list into \emph{blocks} of straight-line operations. Each block ends in a \emph{terminator} that the OS follows at run time (\S\ref{sec:design-composer}), which is a jump to the next block, a branch whose outcome selects among successor blocks, or the program's exit.

\subsubsection{Separate mid-circuit measurements}
The compiler classifies each measurement as \emph{terminal}, if no later operation acts on its qubit or reads or overwrites its bit, or as \emph{mid-circuit} otherwise. Terminal measurements impose no order on the rest of the program, so the compiler removes them from the list, and the OS performs them together when the program completes.

\subsubsection{Convert to layered circuit}
The compiler groups the remaining operations into layers. It places each CZ gate in the earliest layer after every operation that the gate depends on, and it places single-qubit operations and mid-circuit measurements after the most recent layer on their qubit. A conditioned operation also comes after the most recent measurement that writes each bit it reads, and a measurement comes after any earlier reader of the bit it overwrites.

\subsection{Admission Policy}
\label{sec:design-admission}
%Add a sentence to the start to connect with first subsection
%Mention fidelity recursively
After compilation, a user submits the program to the control computer that the OS runs on. There, an admission policy decides whether the program waits in a queue or starts executing on the machine. One pulse cannot execute a layer with more gates than the entanglement zone has cells, so the OS first partitions such a layer into the fewest nearly equal stages that fit. %Programs that cannot execute under any schedule, such as one with more qubits than storage sites, are rejected.

The OS starts executing a program only when the machine has room for it. Let $\mathcal{A}$ be the executing programs, $S$ the number of \emph{storage sites} (the traps of the storage zone), and $C$ the number of entanglement-zone cells. A program $p$ with $n_p$ qubits and widest layer $w_p$ has room when
\begin{equation}
\sum_{a \in \mathcal{A}} n_a + n_p \;\le\; S
\qquad\text{and}\qquad
\sum_{a \in \mathcal{A}} w_a + w_p \;\le\; C.
\label{eq:admit}
\end{equation}
The first condition reserves a storage site per qubit, and the second reserves enough cells for each program. The OS promotes waiting programs strictly in arrival order as completing programs release resources.

%To *introduce something* execution...
These conditions only ensure that programs fit on the machine. To control the quality of execution as well, a user can set a \emph{concurrency cap} $K$ on the number of programs that run in parallel, which trades throughput against \emph{fidelity}, the likelihood that a program runs without error. 
%With more programs executing, the machine completes more work per unit time, but each stage carries more moves and lasts longer, so a program's atoms live longer and accumulate more decoherence, the gradual loss of their quantum state. 
The OS uses $K=4$ by default and $K=2$ in its \emph{fidelity-first} setting.

When the OS first schedules a program into a stage, it assigns each qubit a physical atom and each atom a \emph{storage home}, the storage site where the atom waits between gates. The homes are contiguous sites on the storage row nearest the entanglement zone, and the OS orders them so that qubits that interact often are adjacent (a weighted Cuthill--McKee ordering of the interaction graph). The homes stay fixed for the program's lifetime, so between stages each atom is either at its home or retained in the entanglement zone.

\subsection{Composer}
\label{sec:design-composer}

The composer takes the executing programs and builds \emph{stages} out of their layers. A stage contains CZ gates from several programs that one Rydberg pulse executes, along with the associated single-qubit operations and measurements. To build a stage, the composer visits the executing programs in admission order and includes each program's next layer while the combined gate count stays within the number of cells $C$. It translates each program's qubits to physical atoms and its classical bits to global ones indexed by (program, bit), so programs cannot read or write one another's bits. With a program's final layer, the composer appends the program's terminal measurements and the removal of its atoms.

Before it includes a layer, the composer evaluates the condition of each conditioned two-qubit gate in the layer against the program's classical state, which holds its measurement results so far, and includes the gate only if the condition holds. If a program's next layer depends on a measurement that the OS has generated but the hardware has not completed, the composer \emph{blocks} the program. It excludes the program's layer from this stage, and the remaining programs proceed.

The composer also decides on \emph{reuse}, which keeps an atom in the entanglement zone between stages and saves a trip to storage and back. The composer uses the same reuse strategy as ZAC and MultiQ. If an atom in the entanglement zone has a two-qubit gate in the next layer, the atom stays in its cell. If the two atoms of a pair interact with different atoms in the next layer, one of them stays. %We provide 2 reuse options: The first option is the same as ZAC and MultiQ's. If an atom in the entanglement zone have a 2-qubit gate in the next layer, it stays in its cell. If a pair of atoms interact with different atoms in the next layer, one of them stays. The second option only reuse complete pairs: for a program whose current and next layers are $L_i$ and $L_{i+1}$, each a set of unordered qubit pairs, the composer retains in the zone the pairs
%
% NOTE: the equation and the two sentences below were still printed in your source, but the
% sentence that introduces them is commented out above, so they no longer attach to anything
% ("option 1" and "the second option" are never defined). I left them commented out, unchanged.
% Restore them together with the sentence above if you want both reuse options described.
%\begin{equation}
%R_i \;=\; L_i \cap L_{i+1},
%\label{eq:reuse}
%\end{equation}
%whose atoms already share a cell and are needed there again. Here is the tradeoff: in option 1, a single retained atom would pin its next partner to that atom's cell, breaking the row-coherence of the move-in jobs (\S\ref{sec:design-placer}), which could lengthen circuit makespan. %by 1.2--1.5$\times$. 
%However, the second option increases the number of atom pickup and dropoffs that hurts fidelity.

%Retention is safe by the invariant of Eq.~\eqref{eq:admit}: every unblocked program advances in every stage, so a retained pair is consumed by the very next pulse rather than exposed to one intended for other programs. No pair is retained before a layer containing a conditioned gate, whose program may block or whose gate may be dropped.

For programs with control flow, the composer follows the compiler's terminators. Once it has generated every layer of a program's current block and no measurement that the terminator reads is pending, it executes the block's classical assignments, evaluates the branch, and advances to the successor block. It keeps no atom in the entanglement zone across a block boundary, so each block, and hence each loop iteration, begins with the program's atoms at their homes.

\subsection{Placer, Router, and Instruction Buffer}
\label{sec:design-placer}

Once the composer has built a stage, the placer chooses a cell for each gate, and the router plans the moves that bring the atoms to their cells. The hardware controller then stores these instructions in its instruction buffer and executes them. The placer aims to minimize the number of rearrangement jobs and the distance that atoms travel.

The placer first groups the stage's gates into rearrangement jobs. The order rule of \S\ref{sec:bg-hw} shapes the grouping through two observations. (1) In one rearrangement job, atoms that share a storage row must share a destination row, because the AOD row that picks them up also drops them off together. (2) Two gates can ride in one job only if the spans between their left and right atoms do not overlap. Otherwise, the AOD columns risk crossing one another.

Using observation 1, the placer starts with the gates whose two atoms are in the same storage row. It sorts these gates by interval $(x_{left}, x_{right})$, the x-coordinates of a gate's two atoms. It then repeatedly opens a rearrangement job with the leftmost unassigned gate and adds each later gate that is compatible with the job. A gate is compatible if its interval begins to the right of the last added gate's interval, so no two gates of the job interleave (observation 2), and if the job still has a valid \emph{row map}. A row map sends each of the job's storage rows to a row of cells in the same order (observation 1), and it is valid if every gate finds a free cell under it.%; and (3) under that map the job's longest horizontal move stays within a limit so that one distant gate does not slow every move of the job. \textcolor{red}{TODO: the actual limit and its reason}

Within each job, the placer then chooses the row map and a column for each gate with a two-pass dynamic program. For a candidate row map, the placer orders the job's gates $g_1, \dots, g_m$ by interval. Let $c_i(k)$ be the cost of placing $g_i$ in column $k$, the longer of the two horizontal moves that its atoms make to reach that cell, or $\infty$ if the cell is not free. %Since columns must increase with the gates, the smallest longest move achievable for the first $i$ gates with $g_i$ in column $k$ is
The first pass minimizes the job's longest move. It fills a table $M_i(k)$, the smallest longest move over $g_1, \dots, g_i$ when $g_i$ takes column $k$:
\begin{equation}
M_i(k) = \max\Bigl(c_i(k),\; \min_{k' < k} M_{i-1}(k')\Bigr), \qquad M_1(k) = c_1(k).
\label{eq:placer}
\end{equation}
Taking the minimum over $k' < k$ keeps the gates in order. The smallest longest move that the job can achieve is $m^\ast = \min_k M_m(k)$. If $m^\ast = \infty$, the free cells admit no valid assignment, and this is how the placer decides whether a row map is valid. The placer runs this pass for every admissible row map, scores each map by $\sqrt{{m^\ast}^2 + d_y^2}$, where $d_y$ is the map's longest vertical move, and keeps the map with the lowest score.

%and the job's longest move is $m^\ast = \min_k M_m(k)$. This pass is run for every admissible row map, and the map with the smallest combined horizontal and vertical move is kept. A second pass then minimizes the total move among the assignments that achieve $m^\ast$, over the columns with $c_i(k) \le m^\ast$:
The second pass runs only under the kept map and reduces the total movement. It fills a table $S_i(k) = c_i(k) + \min_{k' < k} S_{i-1}(k')$, with $S_1(k) = c_1(k)$, the smallest total move over $g_1, \dots, g_i$ when $g_i$ takes column $k$, using only the columns with $c_i(k) \le m^\ast$. The placer then backtracks from $\min_k S_m(k)$ to obtain each gate's column. %With prefix minima each pass is $O(mK)$ for a zone of $K$ columns, and when a gate joins a job only its own row of the table is computed, so for a zone of $C$ cells in $R$ rows, with $O(R^2)$ row maps of at most two storage rows, building $J$ jobs costs $O(JCR^2K)$ in the worst case; $R$ and $K$ are fixed by the machine, so the placer is effectively $O(JC)$.
For a gate whose atoms are not in the same row, the placer chooses the available cell closest to the midpoint of the two atoms.

%Because several programs occupy the array, each job is checked against all atoms, not only the stage's: a \emph{pickup guard} rejects any job whose active rows and columns would cross at the trap of a stationary atom (\S\ref{sec:bg-hw}), which would otherwise be carried along. After the move-in, the router emits one Rydberg pulse per entanglement zone and the stage's single-qubit operations, grouped into pulses by gate type (\S\ref{sec:bg-hw}; the baselines are timed under the same rule); mid-circuit measurements become rounds in which the measured atoms are moved to the readout zone, measured, and returned; and the move-out returns each atom to its home unless marked for retention.

Once every gate has a cell, the OS routes the atoms from one placement to the other. This is done by extending ZAC's~\cite{zac} router to include a \emph{pickup guard}: a guard to make sure that one program's atom movements does not unintentionally impact another's.

It then hands the stage's instructions to the hardware controller, of which it assumes only what FPGA-based control systems already provide~\cite{bluvstein2024,fpgarearrange}. The controller buffers the instructions, requests the next stage when its buffer runs low, and reports measurement outcomes to the OS. %The OS never queries the controller for atom positions; it plans against \emph{prospective} positions, those the atoms will occupy once every buffered instruction has executed, together with the fixed homes, which is what lets it run ahead of the hardware.

\subsection{Executing Dynamic Circuits}
\label{sec:design-dynamic}

\begin{figure}[t]
\centering
\includegraphics[width=\columnwidth]{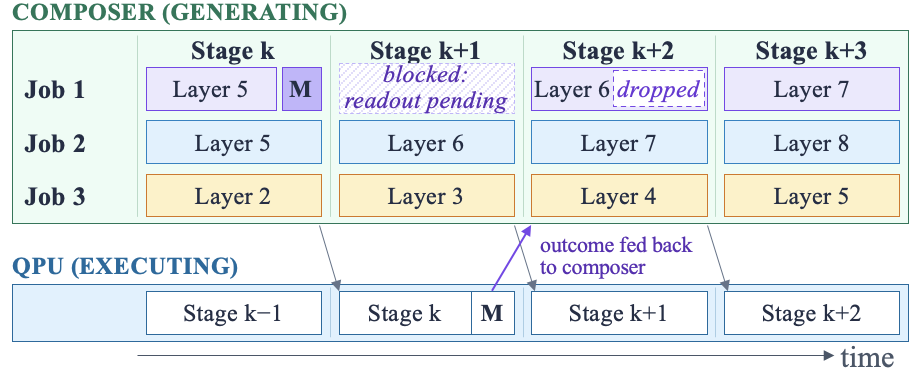}
\caption{Deferred generation. Job~1's layer~6 depends on the measurement M in stage $k$, so the OS leaves Job~1 out of stage $k{+}1$ while Jobs~2 and~3 continue. Once the outcome arrives, stage $k{+}2$ includes only the gates whose conditions hold.}
\label{fig:deferred}
\end{figure}
% Make it a lot more humanish (make it easier to read)
% What happens if a program has a measurement?
% The OS applies a fast method to deal with dynamic circuit. At measurement...
%Overall our method ensures ...
The steps above are straightforward for static circuits, because the compiler's layered circuit fixes every instruction in advance. Dynamic circuits need extra care, because some of their instructions depend on measurement outcomes that arrive only while the program is executing. The OS makes only those instructions wait and keeps every other program running.

For a conditioned single-qubit gate, the OS adds no scheduling delay. The controller applies or skips the gate at issue, after its measurements complete, while the OS continues to generate stages. 

For a conditioned two-qubit gate, the OS uses \emph{deferred generation} (Figure~\ref{fig:deferred}). It generates the gate's layer only after the measurements that the layer depends on complete, so atoms move only for the branch that the program actually takes, and it delays only the dependent program. For loops and runtime branches, the OS follows the blocks and terminators of the control-flow graph at generation time (\S\ref{sec:design-composer}). In every case, the OS overlaps one program's feedforward latency with useful work from the others.

\section{Implementation}
\label{sec:impl}
%Version of all softwares
%What is in python, what in C++
Our system is implemented in Python and C++. The version we use is Python 3.10 and Apple clang version 21.0.0. The overall framework, compiler, and admission policy are written in Python. The time-critical instruction generation path (composer, placer, and router) are implemented in C++. The compiler uses Qiskit for transpilation and as its front end for control flow, accepting \texttt{if\_else}, \texttt{switch\_case}, \texttt{for\_loop}, and \texttt{while\_loop} constructs and classical-variable stores, and lowers them to the layered circuit of \S\ref{sec:design-compiler}.

%Don't mention ZAC too many times.
\subsection{Simulator}
We connect the OS to a simulator of a zoned processor, modeled after those distributed with ZAC and MultiQ~\cite{zac,multiq}, and a simulated hardware controller; the two operate in tandem as one discrete-event simulator. The architecture is a JSON specification in ZAC's format giving the zone geometry and the duration and fidelity of each operation; atom movement follows ZAC's kinematic rule, under which a move of distance $d$ takes time proportional to $\sqrt{d}$. Fidelity follows ZAC's model and is computed identically for every system from its trace, as $f_{2q}^{\,n_2}\, f_{1q}^{\,n_1}\, f_{\mathrm{tr}}^{\,n_{\mathrm{tr}}} \prod_q (1 - t_q/T_2)$ per job, where $n_2$, $n_1$, and $n_{\mathrm{tr}}$ count the job's two-qubit gates, single-qubit gates, and atom transfers (a pickup and a drop-off per move), $t_q$ is the time atom $q$ spends idle between the job's start and finish, and the constants are those from the specification.

To model an operating system we define three kinds of event: a job's arrival at the processor, a request from the hardware controller for more layers, and the completion of a mid-circuit measurement. At each event the simulator notifies the OS; when a response is required, the OS generates one (a stage of placed and routed layers) and returns it with the host time taken to produce it, measured with \texttt{std::chrono} in C++. The simulator advances its clock by that time and then delivers any events that occurred during generation, so a job arriving during generation is seen before the next stage is composed. Between events the clock advances by the modeled duration of each instruction, computed from the architecture specification. The result of a mid-circuit measurement becomes available to the OS when the measurement completes, and any instruction conditioned on it is charged a feedforward delay specified in the architecture file. The simulator does not run in real time; every duration, including the OS's own, is accounted on the simulated clock.

\subsection{Output and Validation}
When a run completes, the simulator writes a trace in the ZAIR format~\cite{zac} extended with two instructions, \texttt{measure} and \texttt{removeQubit}. The trace carries complete timing, including any gaps in hardware activity caused by OS generation, and all reported makespans, queueing delays, and fidelities are computed from it. We verify the system from this trace at two levels. Functionally, the operations the OS emitted must be equivalent to the layered circuit it was given: every instruction's dependencies, including the outcomes a conditioned instruction reads, must be resolved before it executes, and since compiler optimizations such as gate merging are outside the OS's scope, any deviation from the compiled gate sequence is a functional error. Physically, checks confirm that every operation is realizable: each rearrangement job satisfies the AOD constraints of \S\ref{sec:bg-hw} and captures no stationary atom, atoms occupy valid trap locations at every instruction, and every instruction's timestamps are consistent.

% Evaluation section. Included from conference_101719.tex via \input{eval}.
% Referenced as \S\ref{sec:eval} from the design section (buffer size, watermark,
% feedforward latency are configuration parameters described here).
% Budget: ~1 page (2 columns): A ~0.4 col, B ~1 col incl. Fig.~\ref{fig:online} (one column wide), C ~0.3 col, Table~\ref{tab:results} ~0.3 col.
\section{Evaluation}
\label{sec:eval}
 
We evaluate the performance of our system against ZAC and MultiQ as baselines, on a shared hardware model. On a continuous stream of program arrival, we evaluate turnaround, makespan, fidelity, and classical processing time. We also ran a dynamic circuit stream and a case study of sustained workload.

\subsection{Methodology}
\label{sec:eval-method}
All systems run in a discrete-event simulation of the same neutral-atom machine on an Apple M1 with 16GB of RAM. Classical times are wall-clock, the median of five fresh processes.
To keep the comparison fair, we ported the baselines' timed code to C++, like our runtime: ZAC's placer, which both baselines use, and MultiQ's bundling and orchestration.

% ~0.4 column, no figure. Open issues behind these claims: repo/test/EVAL_ISSUES.md.
% Machine: EZ columns from MultiQ's reference architecture (MultiQ/config/zac/general_arch.json), rows
% from the tiles its planner generates with its e2e config, storage widened to 88 columns so MultiQ's
% widest tiles (x 0-261) fit (EVAL_ISSUES M0, M2, M7). Timing and fidelity: ZAC's Table I, set in
% general_arch.json and multiq_call_config.yaml; harness repo/test/trace_fidelity.py (avg_fid_lin).
% ZAC's simulator (ZAC/zac/simulator/simulator.py:77) leaves the idle-atom Rydberg factor commented
% out; the harness follows the code. Row-wise 1Q rule: EVAL_ISSUES T6 (HW.py, cpp/HW.cpp,
% test/fair_timing.py).
\begin{table}[t]
\centering
\footnotesize
\begin{tabular}{@{}lll@{}}
\toprule
& Parameter & Value \\
\midrule
\multirow{3}{*}{\shortstack[l]{Machine}}
& Storage & $35{\times}88$ traps, 3\,$\mu$m pitch \\
& Entanglement zone & $5{\times}22$ cells, $12{\times}10$\,$\mu$m pitch \\
& AODs & 4 \\
\midrule
\multirow{5}{*}{\shortstack[l]{Timing}}
& Rydberg pulse & 0.36\,$\mu$s \\
& 1Q pulse (per AOD row) & 52\,$\mu$s \\
& Atom transfer & 15\,$\mu$s \\
& Move by $d$ & $\sqrt{d/a}$, $a=2750$\,m/s$^2$ \\
& Readout & 100\,$\mu$s \\
\midrule
\multirow{4}{*}{\shortstack[l]{Fidelity}}
& 2Q gate & 0.995 \\
& 1Q gate & 0.9997 \\
& Atom transfer & 0.999 \\
& $T_2$ (linear decay) & 1.5\,s \\
\bottomrule
\end{tabular}
\caption{Machine and model parameters, identical for all systems.}
\label{tab:params}
\end{table}

%We are running on this benchmarks which is introduced by MultiQ 
\textbf{Neutral atom machine model.} The machine configuration is in Table~\ref{tab:params}, a machine MultiQ supports~\cite{multiq}. 
Each move is assigned to whichever AOD becomes free first; a move cannot start until every earlier move that uses one of its traps has finished. 
%Like ZAC, the rule does not check atom collisions of concurrent moves. 
Single-qubit gates use row-wise rule that agrees with MultiQ: gates are applied one row at a time, with one shared pulse.
A mid-circuit readout takes 100\,$\mu$s from imaging to the classical decision~\cite{cavitymcm}. It occupies only the readout zone: other programs' moves and gates may proceed meanwhile.
%The baselines' own timestamps violate these constraints (ZAC overlaps single-qubit gates with atom moves; MultiQ overlaps moves of different programs on the AOD), so we recompute their start times from their instruction dependencies. 
%The original ZAC serializes every single-qubit gate, which would put it at a disadvantage, so we modified it to use the row-wise gate to ensure fairness.

\textbf{Benchmarks.} We construct both a static circuit set to compare with previous works, and a dynamic circuit set to show the support for dynamic circuits. The static set contains 23 circuits with 11--98 qubits, 18 from QASMBench~\cite{qasmbench} and five from MQT Bench~\cite{mqtbench}.
% EVAL_ISSUES B1: MultiQ's hamsim_n18 has no source and is omitted.
%As in ZAC, barriers and seca\_n11's two mid-circuit measurements are removed.
The dynamic set is 79 instances of 13 dynamic-circuit families in dynamarq~\cite{dynamarq}. Jobs drawn from the benchmark set arrive as a Poisson process of rate $\lambda$, which we sweep from 20 to 2000.

\textbf{Experiment settings.} 
We evaluate the default and \emph{fidelity-first} settings of our system against ZAC and MultiQ. Neither baseline accepts jobs during execution, so we invoke them with a runtime wrapper: ZAC compiles and runs each job alone in arrival order, and MultiQ bundles every waiting job either as soon as the machine is free (\emph{asap}) or 1\,ms after the first job of a new batch arrives (\emph{batch}).
% EVAL_ISSUES D1, M4: list the MultiQ modifications and the commit hash; SA placement status.
%Beyond the timing rules above, we modified MultiQ only to schedule all tiles on the machine's shared AODs; 
We set MultiQ's performance weight to 0.4, the value its authors recommend~\cite{multiq}.
% eval_multi_aod CONFIGS["compact"] + max_active 2: storage_layout squat_box, row_parking simple.
%Our system gives each program a compact block of storage homes next to the entanglement zone, keeps an atom in the zone when it has a gate in the next layer, and uses a concurrency cap of four, or two in the fidelity-priority setting (\S\ref{sec:design-admission}). Its OS plans up to 32 instructions ahead of the hardware (buffer and watermark of 32).

\textbf{Metrics.} We report mean turnaround (finish minus arrival: how long a user waits for a result), makespan (time to complete the whole set), and per-job fidelity under this model. Turnaround and makespan contains both atom mechanics and the classical computation each system does while jobs run (our system's placement and routing, MultiQ's bundling and orchestration); ahead of time compilation is uncharged at runtime (\S\ref{sec:eval-classical}). %Makespan counts the same classical work, except in Fig.~\ref{fig:aods}, which isolates hardware scaling; 
%Fidelity is ZAC's fidelity model~\cite{zac} : a job's fidelity is the product of its gate and transfer fidelities and a linear decoherence factor $1-t_{\mathrm{idle}}/T_2$ per qubit. Jobs under our system accumulate decoherence from the moment their atoms are loaded.

\subsection{Online, Continuous Operation}
\label{sec:eval-online}

% ~1 column including Fig.~\ref{fig:online}.
\begin{figure}[t]
\centering
% figures/plot_online.py: four-AOD rows of eval_multi_aod.py, mean over arrival seeds 0-4 (figures/seeds.py).
% (a), (b) classical_on rows (each seed the median of 5 fresh processes). Solid line = "compact, cap 4"
% (default), dotted = "compact, cap 2" (fidelity priority). The fidelity panel (c) was removed for space.
\includegraphics[width=\columnwidth]{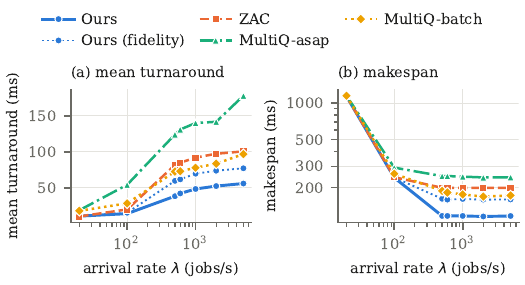}
\caption{Online scheduling of the 23-circuit workload as the arrival rate $\lambda$ grows: (a) mean turnaround and (b) makespan, with our runtime and MultiQ's orchestration on the clock (ZAC compiles ahead of time, uncharged).}
\label{fig:online}
\end{figure}

% Sources: eval_multi_aod.py, aods = 4, mean over arrival seeds 0-4 (figures/seeds.py; MultiQ shared AODs;
% ZAC fidelity on its re-timed schedule), py310. Saturated = 500-5000 jobs/s. Default = "compact, cap 4",
% fidelity priority = "compact, cap 2". classical_on mean turnaround: cap 4 38-56 ms, best baseline (batch) /
% cap 4 1.60-1.90 (p95 1.55-1.90), ZAC / cap 4 1.80-2.14, asap / cap 4 2.71-3.25; cap 2 60-77 ms, best / cap 2
% 1.12-1.26. classical_on makespan: cap 4 115-117 ms, ZAC / cap 4 1.70-1.72, asap 2.09-2.14, batch 1.46-1.61;
% cap 2 159-162, ZAC / cap 2 1.23-1.25, asap 1.53-1.57, batch 1.06-1.16. hw makespan: cap 4 114.1-117.4,
% asap 119.2-124.9 (asap / cap 4 1.03-1.07). Fidelity (hw): cap 4 0.467-0.470 (8.6-9.3% below ZAC 0.515,
% -2.8..+0.2% vs asap 0.469-0.481, 1.2-7.6% below batch 0.476-0.506); cap 2 0.494-0.498 (3.3-4.0% below ZAC;
% batch up to 2.3% higher at 500-1000 jobs/s). cap 2 vs cap 4: turnaround 1.38-1.56x, makespan 1.37-1.39x,
% fidelity +5.3-5.9%. Classical cost (classical_on - hw_only mean turnaround): cap 4 -0.9..+1.6 ms,
% batch 6-37 ms. Atom moves per job (stream, seed 0): ours 120.3, MultiQ 120.5.
Our system admits a new program continuously while other programs are executing. ZAC admits one only when the previous circuit finishes, and MultiQ only when its current batch completes. %At $\lambda\le100$ jobs/s the last arrival sets the makespan, so in hardware time all systems finish within 3\% of each other; with classical work counted, MultiQ's (asap) orchestration already adds 19\% at 100 jobs/s. 
Jobs begin to queue up at $\lambda=100$, where one waits 11\,ms on average under ZAC and 1.4\,ms under our system. From $\lambda=500$ jobs arrive faster than any system can serve them, and the machine is saturated.
Table~\ref{tab:results} summarizes the result at 2000 jobs/s.

% At low load ($\lambda\le100$ jobs/s) jobs rarely overlap: in hardware time all systems finish within 3\% of each other, and with classical work counted MultiQ's (asap) orchestration already adds 19\% at 100 jobs/s. From $\lambda=500$, programs start to run concurrently.

\textbf{Turnaround.}
Once jobs overlap, our system has the shortest mean turnaround of every system at every rate (Fig.~\ref{fig:online}(a)): 38--56\,ms, $1.6$--$1.9\times$ shorter than the best baseline, MultiQ (batch) ($1.55$--$1.90\times$ at the 95th percentile), $1.8$--$2.1\times$ shorter than ZAC's and $2.7$--$3.3\times$ shorter than MultiQ's (asap).
MultiQ's orchestration sits on the critical path: asap fixes each batch only when the machine frees, so orchestration cannot overlap execution. %and raises its mean turnaround $2.7$--$3.3\times$ (from 17 to 54\,ms already at 100 jobs/s). 
With a fixed window, MultiQ (batch) orchestrates during the previous batch and pays 6--37\,ms. Our system generates instructions while the hardware runs and pays at most 2\,ms.

\textbf{Makespan.}
Makespan includes idle time before the last arrival, so it distinguishes the systems only once jobs arrive fast enough ($\lambda > 100$) to overlap (Fig.~\ref{fig:online}(b)).
Under load our system finishes the stream in 115--117\,ms: $1.70$--$1.72\times$ sooner than ZAC, $2.09$--$2.14\times$ sooner than MultiQ (asap) and $1.46$--$1.61\times$ sooner than MultiQ (batch). The idle time between MultiQ (asap)'s batches pushes its makespan to 243--249\,ms.
Our online scheduling and faster heuristics save classical processing time without compromising hardware time: counting hardware alone our system still has the shortest makespan, 114--117\,ms, against 119--125\,ms for MultiQ (asap), 126--182\,ms for MultiQ (batch), and 199\,ms for ZAC.

\textbf{Fidelity.}
Our system's mean fidelity under load, 0.47, matches MultiQ's 0.49 to within 4\%, and is 8\% below ZAC's 0.51, which runs one job at a time so no other program prolongs it. 
%Compact storage homes and keeping atoms in the zone between gates make our system move as few atoms as MultiQ (120 per job); 
The loss is mainly from decoherence, since four programs share the AODs and each job's atoms live in the machine longer. It is paid only when the machine is busy: at light load ($\lambda=20$) our system's fidelity is 0.51, within 1\% of ZAC's.
In the fidelity-first mode, fidelity rises to 0.494--0.498, within 4\% of ZAC's and above MultiQ's (asap); MultiQ (batch) is up to 2.3\% higher at 500--1000 jobs/s and lower beyond. The fidelity mode costs $1.4$--$1.6\times$ in turnaround and $1.4\times$ in makespan, yet still gives the shortest time of every system.

\subsection{Classical Overhead}
\label{sec:eval-classical}
Moving placement and routing to runtime makes the ahead of time compilation nearly free: our system compiles all 23 circuits in 0.20\,s (at most 21\,ms each), against 0.86\,s for MultiQ and 2.5\,s for ZAC. %Both baselines' placement runs in the C++ port of ZAC's placer; ZAC's original Python implementation takes 111\,s.
The cost moves to the runtime OS, but it stays off the critical path: our C++ runtime spends 67\,ms placing and routing the whole workload, about 0.25\,ms per stage while the four AODs execute about 0.42\,ms per stage, so generation keeps ahead of the hardware. The widest stages take longer to plan, about 1\,ms at the 99th percentile and under 3\,ms at worst, but the controller's 32-instruction buffer absorbs them: with generation time charged, makespan stays within 3\% of the ideal case in which the hardware never waits for generation, at every arrival rate. %(up to 18\% slower for the Python implementation).
MultiQ's runtime bundling and orchestration, by contrast, sit between batches and double its (asap) makespan, from 119 to 243\,ms at 2000 jobs/s. In summary, even counting its runtime placement, our system's total classical time, 0.27\,s (0.20\,s compiling, 0.07\,s at run time), is $9.2\times$ less than ZAC's compilation, and $3.6\times$ less than MultiQ's compilation and orchestration under either policy. %and charging ZAC's compilation to the stream raises its makespan from 199 to about 500\,ms.

\subsection{Dynamic Circuits}
\label{sec:eval-dynamic}

% Default setting (cap 4), 100 us readout, readout_overlap, seed 0, hw_only, C++ (scratch dynserial4.py):
% stream 495.3 ms, 343 readout instructions, sum of solo makespans 731.9 ms -> 1.48x (stall model: 474.9 ms,
% 1.54x). The overlap-vs-stall comparison is omitted for now: at cap 4 overlap is +3% makespan / +3% turnaround
% at 100 us and -1% / -7% at 1 ms (seed means, scratch dynseeds.py); at cap 2 -5% / -12% and -9% / -18%
% (readout_sweep_v3; EVAL_ISSUES R4, PLAN_dynamic_planning.md). Python == C++ traces, validate_trace and
% trace_semantics pass in both readout models.
% ~0.3 column. Sources (commit f74ff28, py310): F4 repo/test/results/dynamarq_workload_v3
% (workload.csv: 79 jobs, 13 families, all valid, py == cpp; baselines.csv: ZAC
% unsupported_semantics_lost 13/13, MultiQ unsupported 10, unsupported_semantics_lost 3);
% F7 repo/test/results/cond2q_v2 (per_instance.csv hw_overhead_vs_oracle over 12 instances:
% geomean 3.2%, mean 3.5%, max 26.6%; workload.csv hw_only: solo-serial 151.4 ms vs stream 105.2 ms
% = 1.44x, idle_blocked_us 0; C++ classical-on: 154.8 vs 102.1 ms = 1.52x; baselines.csv: ZAC
% semantics lost, MultiQ unsupported on all 4 families).
Neither baseline executes dynamic circuits correctly (Table~\ref{tab:results}): on the 79 dynamarq jobs (13 families), ZAC compiles every family only by dropping its mid-circuit measurements and conditions, and MultiQ rejects ten families and drops the semantics of the other three. Our system runs all 79, and every trace passes our semantics check.
Multiprogramming carries over to dynamic circuits: the stream, with 343 mid-circuit readouts, finishes $1.5\times$ sooner than running its jobs one at a time.

\subsection{Case Study on Sustained Load}
\begin{figure}[t]
\centering
% figures/plot_stream.py: repo/test/results/review_exp_v1, 200-job stream, mean over arrival seeds 0-4, classical work charged.
\includegraphics[width=\columnwidth]{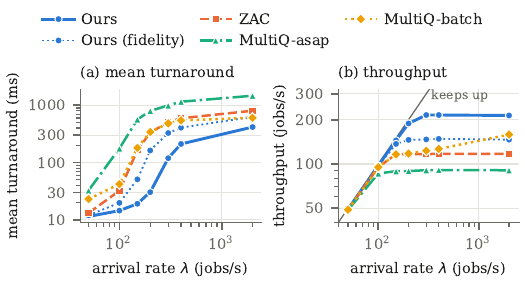}
\caption{Sustained load on a stream of 200 jobs. (a) mean turnaround and (b) throughput against the arrival rate $\lambda$. On the gray line a system completes jobs as fast as they arrive.}
\label{fig:stream}
\end{figure}
To evaluate performance under sustained load, we ran a stream of 200 jobs drawn randomly from the static set. Fig.~\ref{fig:stream}(b) shows each system's \emph{capacity}, the maximum arrival rate at which its throughput can keep up. MultiQ(batch) and ZAC saturates at 117 jobs/s. %MultiQ (batch) saturates at the same rate, because its 1\,ms window gathers at most four jobs until arrivals are much faster (158 jobs/s at $\lambda=2000$). 
MultiQ (asap) saturates near 90 jobs/s: its batches grow with the queue, and so does the orchestration between them. Our system keeps up to 215 jobs/s, $1.8\times$ ZAC's capacity, and to 147 jobs/s in the fidelity-first mode.

%Between these capacities the difference is one of kind, not degree (Fig.~\ref{fig:stream}(a)): the baselines' queues grow for as long as jobs arrive, while ours stays bounded. At $\lambda=100$ our mean turnaround is 14.5\,ms, against 32\,ms for ZAC and 42\,ms for MultiQ (batch); at $\lambda=200$ it is 31\,ms against 334\,ms for ZAC, $11\times$ longer.

\begin{table}[t]
\centering
\footnotesize
\setlength{\tabcolsep}{4pt}
\begin{tabular}{@{}llrrr@{}}
\toprule
Workload & System & Makespan & Mean turn- & Fidelity \\
& & (ms) & around (ms) & \\
\midrule
\multirow{5}{*}{\shortstack[l]{Static\\(23 jobs)}}
& ZAC & 198.7 (1.00$\times$) & 97.3 (1.00$\times$) & 0.51 \\
& MultiQ (asap) & 242.9 (0.82$\times$) & 141.8 (0.69$\times$) & 0.48 \\
& MultiQ (batch) & 168.6 (1.18$\times$) & 83.5 (1.17$\times$) & 0.49 \\
& Ours & 115.4 (1.72$\times$) & 52.3 (1.86$\times$) & 0.47 \\
& Ours, fidelity & 159.2 (1.25$\times$) & 73.7 (1.32$\times$) & 0.50 \\
\midrule
\multirow{2}{*}{\shortstack[l]{Dynamic\\(79 jobs)}}
& ZAC, MultiQ & $\times$ & $\times$ & $\times$ \\
& Ours & 509.5 & 112.8 & 0.62 \\
\bottomrule
\end{tabular}
\caption{Results per workload at $\lambda=2000$ jobs/s. Ours, fidelity is the fidelity-first setting. In parentheses: speedup over ZAC (ZAC's value divided by the system's). $\times$: the system cannot run the workload correctly.}
\label{tab:results}
\end{table}

%add subsection

\section{Conclusion}
\label{sec:conclusion}
 
Moving atom placement and routing from the compiler to the runtime is practical on a zoned neutral-atom processor: our system generates each stage faster than the hardware executes the previous one, so its own work costs under 3\% of makespan. Deciding at run time lets programs be admitted as space frees rather than in batches, binds them to the machine only at admission, and executes arbitrary dynamic circuits, which neither baseline runs. On online workloads our system reduces makespan by 1.5--2.1$\times$ and mean turnaround by 1.6--1.9$\times$, with fidelity within 8\% of previous works, and 3.6--9.2$\times$ less classical processing time. %Our scope focused on the reducing the classical processing time of circuits while keeping the execution time competitive. 
Future directions include improving the fidelity of runtime schedulers or developing a logical layer scheduler on top of this system.

\section{Acknowledgements}
We thank Joseph Ao for developing an AI-driven autoresearch platform built on our system, which uses our system as a research environment to automate the exploration of operating-system designs for neutral-atom quantum computers.

\section{Content Generated by AI}
We conceived and developed the ideas in this paper ourselves. We use LLMs to write code, improve heuristics, and translate code between Python and C++. All content generated by AI was generated using the Claude family of models. %(Opus 5.5 and Fable 5.1). 
However, all code was verified manually to make sure the intended outcome was produced and evaluations were conducted fairly across the different tools. In the paper, we use AI to generate figures, enhance the initial phrasing, keep wording consistent, and cut down on length. %All figures were generated using the help of AI based on an initial design that was manually created. 
While AI assisted the process, every component of the paper was finalized manually.

\newpage

\printbibliography

\end{document}